\documentclass[11pt]{article}
\usepackage[a4paper,margin=2.3cm]{geometry}
\usepackage{amsmath,amssymb}
\usepackage{graphicx}
\usepackage[font=small,labelfont=bf,labelsep=period]{caption}
\usepackage{booktabs,array}
\usepackage{multirow}
\usepackage[hidelinks]{hyperref}
\usepackage{xcolor}
\newcommand{\ang}[1]{\ensuremath{#1^\circ}}

\newcommand{\eA}{e\ensuremath{^-}/\AA\ensuremath{^2}}
\newcommand{\run}[1]{\paragraph{#1}}

\graphicspath{{figures/}}
\newcommand{\fig}[2][\textwidth]{\IfFileExists{figures/#2.pdf}{\includegraphics[width=#1]{#2}}%
{\fbox{\parbox{.9\textwidth}{\centering\vspace{1.5cm}\textcolor{red}{[figure \texttt{\detokenize{#2}} pending]}\vspace{1.5cm}}}}}

\usepackage[super,square,comma,sort&compress]{natbib}
\usepackage{float}
\title{\textbf{Mapping Cellulose in the Plant Cell Wall by Self-Supervised Denoising of Low-Dose 4D-STEM Data}}
\author{Daniel Khaykelson*, Mathias Nero, Tom Willhammar*}
\date{}
\begin{document}
\maketitle
\newcommand{\NBnear}{4.8}
\newcommand{\NBnearpct}{81}
\newcommand{\NBfarpct}{73}
\newcommand{\NBrand}{9.0}
\newcommand{\NBrandpct}{54}
\newcommand{\RScommonFlat}{5.2}
\newcommand{\RScommonNN}{5.1}
\newcommand{\RScommonBig}{4.7}
\newcommand{\RScommonNb}{4.1}
\newcommand{\RSncommon}{1207}
\newcommand{\DCfall}{59}
\newcommand{\DCtwo}{5.5\,$\pm$\,0.4}
\newcommand{\DCone}{5.3\,$\pm$\,0.5}
\newcommand{\DCsecond}{23}
\newcommand{\RDdetA}{84}
\newcommand{\RDdetB}{57}
\newcommand{\RDdetF}{11}
\newcommand{\RDnnA}{86}
\newcommand{\RDnnB}{57}
\newcommand{\RDnbA}{93}
\newcommand{\RDnbB}{73}
\newcommand{\RDundet}{16}
\newcommand{\SHUFnorm}{\ang{10}--\ang{12}}
\newcommand{\SHUFpca}{\ang{6.2}}
\newcommand{\BREAKTEXT}{At dose~1, in stripes of any width, pooling reports the correct direction at 78--87\% of the positions, against 66--68\% for single-frame N2N and 57--59\% for the conventional analysis, whichever scan it was trained on. At the isolated grains it is right at only 41--44\% (N2N: 62\%), and it gives a wrong direction to 13\% of them when trained with interfaces everywhere and to 36\% when trained on the mostly uniform scan, where the single-frame methods give none. Pooling thus works wherever at least some neighbours match and fails where none do, and the more uniform the scan it learned from, the more it trusts the neighbours.}

\noindent Department of Chemistry, Stockholm University, Stockholm, Sweden\\
Correspondence: Daniel Khaykelson (daniel.kh@su.se), Tom Willhammar (tom.willhammar@su.se)


\begin{abstract}
Composite materials play a crucial role in everyday life, from advanced carbon-fiber materials to naturally grown
wood. Many of them are built from crystalline fibers embedded in a continuous matrix, and their properties depend on
how the fibers are organized at the nanoscale. Four-dimensional scanning transmission electron microscopy (4D-STEM)
is well suited to study this organization, but many such materials are highly beam sensitive, and the dose they
tolerate allows at best a single measurement, with signals close to the noise level. To address this problem, we
adopted a self-supervised denoising network with hidden patches, which avoids several requirements of other
methods: a second exposure, similar neighboring scan positions, or uncorrelated detector counts. We apply it to a
scan series of a plant cell wall, combined with multislice simulations, and show that the boundary between
two layers of differently oriented cellulose microfibrils, and the region where they overlap, can be resolved from single
diffraction patterns. More broadly, the approach opens the door to studying materials that tolerate only extremely low
doses at the level of single diffraction patterns.
\end{abstract}

\section{Introduction}

Composite materials play a crucial role in everyday life, from the cellulose of wood, paper and
textiles\cite{klemm2005,moon2011} to the chitin of insect cuticle and the fibers of engineered
composites.\cite{fratzl2007,wegst2015} Many of them are built from crystalline fibers embedded in a softer,
continuous matrix. While the crystal structure of the fiber itself is usually well known, the properties of the
composite depend on how the fibers are arranged: on the direction in which they run, on how well they are aligned,
and on how regions of different direction meet. Because this arrangement varies over tens to hundreds of nanometers,
understanding these materials requires structural information at that scale.

The plant cell wall is the most abundant composite of this kind, and it illustrates how much remains unknown at the
nanoscale. It consists of cellulose microfibrils, a few nanometers wide, in a matrix of hemicelluloses, pectin, lignin
and proteins.\cite{cosgrove2005} The microfibrils are crystalline and the matrix is amorphous, so that in a
diffraction pattern the matrix contributes a diffuse background beneath the cellulose reflections. The wall is built from layers whose microfibrils run in different directions, and
the angle between the microfibrils and the cell axis is, together with density, a principal determinant of the
stiffness of wood and plant fibers.\cite{donaldson2008,barnett2004,reiterer1999} X-ray scattering gives this angle
as an average over micrometers, whereas electron diffraction of isolated microfibrils gives the structure of the
crystal.\cite{nishiyama2002,ogawa2019} Much less is known about the scale in between, such as how two layers meet
inside the wall and how well the microfibrils of one layer are aligned. This information has to come from the intact
wall, at a resolution of tens of nanometers.

Four-dimensional scanning transmission electron microscopy (4D-STEM) is well suited to provide such information,
because it records a diffraction pattern at every position of a scanned probe.\cite{ophus2019} In the standard
analysis, the Bragg peaks of every pattern are located, and their positions give maps of crystal orientation and
grain boundaries.\cite{py4dstem} Such maps are routine for metals and semiconductors, and the method has also been
applied to organic and biological materials, including
cellulose,\cite{panova2019,bustillo2021,khaykelson2025,willhammar2021,nero2024,nero2025} where self-supervised
learning can in addition sort the patterns of a scan into structural classes without labels.\cite{khaykelson2026}
4D-STEM is therefore the natural technique for mapping the arrangement of the fibers in a composite.

Many of these materials, however, are highly sensitive to the electron beam, and the dose they tolerate leaves the
signal close to the noise. Organic materials are damaged after only a few electrons per square
{\aa}ngstr\"om,\cite{egerton2019,chen2020,biran2022} and cellulose loses its crystalline order after a dose of the
order of 1--10\,\eA.\cite{kaushik2015} Each pattern then contains few electrons, so that weak reflections approach
the noise level,\cite{houben2025} and peak finding misses some reflections while picking up noise in their place.
Learned analyses are limited in the same way, as the information that a model extracts from a measurement falls
predictably with its signal-to-noise ratio.\cite{gowri2026}
The usual remedy is to average the patterns of neighboring positions, which works well inside a uniform region but
blurs the boundaries between regions, often the features of most interest. The dose that the specimen tolerates,
rather than the instrument, thus often limits what can be mapped.

Denoising can extract more from each pattern, and each of the available approaches rests on a requirement of its own.
Low-rank methods use the similarity of the patterns across the whole scan,\cite{zhang2020,sadri2024} and a recent
deep-learning method denoises each pattern together with those of the neighboring scan
positions.\cite{kamijo2026} Both assume that the same structure is sampled more than once, across the scan or at
adjacent positions, which holds for extended crystals and less so where the structure changes from one probe
position to the next, as at the boundary between two regions. Self-supervised methods that work on single patterns
do not need this assumption. In Noise2Noise, a network learns to predict one noisy measurement from another, which
requires only that the noise of the two is independent.\cite{lehtinen2018} The second measurement can be a second
exposure of the same position, but this doubles the dose and, in a beam-sensitive specimen, records a structure
that the first exposure has already changed. For a counting detector, the two measurements can instead be obtained
by dividing the counts of one pattern at random (a binomial split).\cite{krull2024,neufeld2024} Self-supervision on
single patterns of a single exposure therefore appears well suited to specimens that change under the beam and from
one position to the next.

The independence of the noise is, however, not guaranteed on the detectors commonly used for 4D-STEM. In a
hybrid-pixel detector, the charge generated by one electron spreads over several neighboring pixels, and the electron
is counted more than once.\cite{ballabriga2011,mcmullan2007} The two halves of a divided pattern then share electrons,
and a network trained on them can learn to keep part of the noise; blind-spot networks, which predict each pixel
from its surroundings,\cite{krull2019,batson2019} are affected in the same way. A remedy was introduced for
correlated noise in light microscopy, in the form of blind-spot networks with an enlarged blind
region,\cite{broaddus2020} and Kim et al.\ recently chose the size of this region from the measured noise
correlation of electron micrographs.\cite{kim2025} To our knowledge, this approach has not been applied to electron
diffraction, and the effect of charge sharing on the binomial split has not been examined. A remedy for charge
sharing thus exists, and diffraction data are a natural place to test it.

In this work, we adapt this remedy to low-dose 4D-STEM and use it to map the cellulose in a plant cell wall
(\textbf{Figure~1}). The network predicts each pixel of a pattern from the rest of the same pattern while a
small patch around the pixel is hidden; the size of the patch is measured from the data, and neither a second
exposure nor a neighboring position is used. After denoising, single patterns show the cellulose reflections, and
standard peak finding gives the microfibril direction at every scan position. The resulting map shows two wall
layers, the boundary between them, and a region where the two layers overlap, and a simple structural model, tested
by multislice simulation, is consistent with the patterns of all three. More broadly, the approach can be used for
other beam-sensitive materials and other charge-sharing detectors, as long as the diffraction features are wider
than the hidden patch.

\begin{figure}[tbp]\centering\fig[\textwidth]{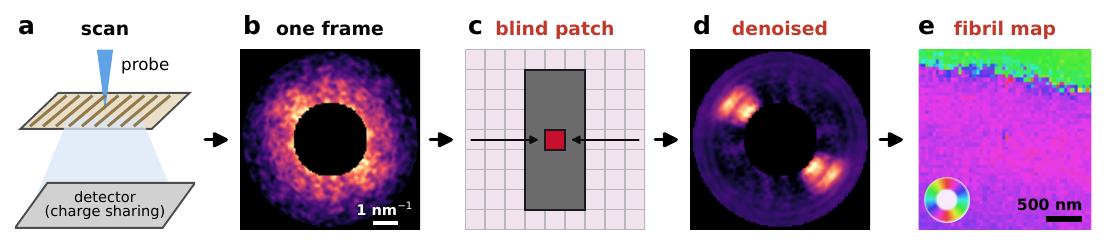}
\caption{From a noisy scan to a microfibril map.
a) Measurement. A nearly parallel electron probe (300\,kV, convergence semi-angle 0.09\,mrad, 2\,pA) is scanned in
steps of 50\,nm over a section of plant cell wall about 200\,nm thick, and one diffraction pattern is recorded at every
position in 5\,ms on a Medipix3 detector. In this detector an electron leaves counts in several neighboring pixels
(charge sharing), so the noise of neighboring pixels is not independent.
b) One recorded pattern of scan 1 (magma color scale, the central beam is masked; scale bar 1\,nm$^{-1}$). The cellulose reflections cannot
be told from the noise.
c) The blind patch. The network predicts the value of one pixel (red) from the rest of the same pattern, while a patch
around that pixel (gray) is hidden from it. The patch covers the range over which the noise of the detector is
correlated, so the network cannot copy the noise of the target pixel and learns only what the rest of the pattern
tells about it. It is trained on the scan itself; no clean patterns, no simulation and no neighboring scan positions
are used.
d) The pattern of (b) after the network. Two pairs of arcs appear, the (200) reflection and, inside it, the
unresolved (110)/(1$\bar{1}$0) reflections of cellulose I$\beta$.
e) The microfibril direction at every scan position, read from the (200) arcs of the denoised patterns
($50\times48$ positions; scale bar 500\,nm). Color gives the direction; on the ring at the lower left, a
microfibril that points from the center to a point of the ring has the color of that point.}
\end{figure}

\section{Results and Discussion}

\subsection{Low-dose diffraction on a charge-sharing detector}

At a dose that cellulose tolerates, a single diffraction pattern of the cell wall shows no visible
reflections (Figure~1a,b). We recorded 4D-STEM data of a section of plant cell wall, about 200\,nm thick,
with a nearly parallel probe that was scanned in steps of 50\,nm, and one diffraction pattern was recorded at each position in
5\,ms on a Medipix3 detector. The same area of $50\times48$ positions was scanned six times, so that each scan is a
separate measurement of the same structure at a higher accumulated dose (0.25\,\eA\ per scan averaged over the scanned area, and a few \eA, in the range of 1 to 3,
inside the probe; Experimental Section). In a single
pattern of the first scan, the cellulose reflections cannot be told from the noise (Figure~1b). Such data are common for beam-sensitive materials: the information is present in the scan as a whole, but it is not visible in any one pattern.

Two properties of this experiment guided the choice of the denoiser: the specimen changes under the beam, and the counts of the detector are correlated. Noise2Noise,\cite{lehtinen2018} in which a network is trained to predict a second exposure of the same position from the first, works well on these data. It requires two exposures of every position, however, and in a beam-sensitive specimen the second exposure records an object that the first has already changed (Figure~S1, Supporting Information). Self-supervised Noise2Noise with a binomial split,\cite{krull2024,neufeld2024} in which the counts of one pattern are divided at random into two halves, requires a single exposure. It assumes that the two halves are independent, and on a hybrid-pixel detector they are not: an electron leaves four to five counts, spread over neighboring
pixels,\cite{ballabriga2011,mcmullan2007} so that the halves remain correlated and the network reproduces part of the noise (Figure~S2 and Table~S1, Supporting Information). In a simulation, the binomial split performs as well as Noise2Noise with two exposures when the counts are independent, and loses much of its gain with charge sharing (Figure~S3, Supporting Information). On our data, it improves peak finding moderately (Figure~S4, Supporting Information). A denoiser for these data should therefore work on a single exposure and take the correlated counts into account.

The blind patch, a blind-spot network\cite{krull2019,batson2019} with an enlarged hidden region,\cite{broaddus2020,kim2025} meets both conditions: it is trained on single patterns, and it hides the correlated pixels from the network (Figure~1c). The network
predicts the value of one pixel from the rest of the same pattern, while a patch of a few pixels around the target is
masked, so that it cannot copy the noise of the target pixel and can only learn what the rest of the pattern says
about it. We measured the range of the noise correlation on the data and chose the patch to cover it. This choice
suits patterns whose features are wider than the patch, because the rest of the
pattern then still carries information about the hidden pixels. This holds for the broad arcs of cellulose and
equally for the diffraction disks and spots of many 4D-STEM experiments, which extend over many detector pixels.
Only a reflection as small as the patch itself, a sharp spot of a few pixels, would be hidden
together with its noise and calls for a detector with less charge sharing or a finer sampling. The network
was trained on the scan itself, without clean patterns, simulations or neighboring scan positions. After the
network, the pattern of Figure~1b shows two pairs of arcs, the (200) reflection of cellulose I$\beta$ and, inside it,
the unresolved (110) and (1$\bar{1}$0) reflections (Figure~1d). A direction can then be read from every pattern, which
gives the map of Figure~1e.

\subsection{Single patterns}

After the network, a single pattern shows the cellulose reflections that the standard treatment leaves
hidden in the noise (\textbf{Figure~2}). After the standard treatment, in which the
background is removed and the pattern is smoothed (Figure~S5, Supporting Information), a single pattern shows bright patches on and off the cellulose
rings, and none of them can be assigned with confidence (Figure~2b). The average of the 24 neighboring positions
shows the arcs clearly (Figure~2c), but it describes an area of $250\times250$\,nm and not one position. The
blind-patch pattern of the single position shows the same arcs at the same azimuth, with the (110) and (200) arcs
separated (Figure~2d), and because the network never saw the neighbors, their average is an independent check of what it
recovered. Throughout this work we accept a result of the network only when it is confirmed in this way, by the
neighbors or by a second scan.

\begin{figure}[tbp]\centering\fig[0.92\textwidth]{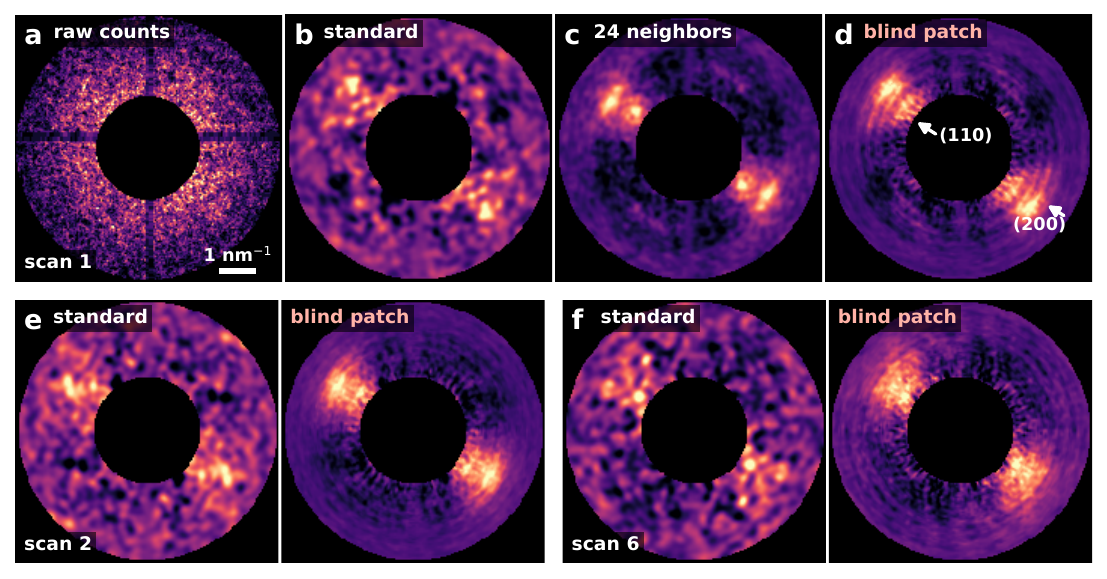}
\caption{Single diffraction patterns of cellulose, standard analysis and blind patch.
All patterns are from one scan position, followed through the dose series; magma color scale, each pattern scaled
between its 1st and 99.7th percentile; the central beam is masked. The position was chosen as the one whose arcs
are strongest in scan 6 and is a best case; Figure 3 gives the statistics over all patterns.
a) Raw counts of the pattern in scan 1. The dark cross is the gap between the four chips of the detector. Scale bar
1\,nm$^{-1}$.
b) The same pattern after the standard analysis: detector and background corrections, then a Gaussian filter
(2\,pixels). Bright patches lie on and off the rings, and none can be assigned with confidence.
c) Average of the 24 neighboring positions ($5\times5$ block, $250\times250$\,nm, the center pattern left out),
standard analysis. The arcs are clear, at the price of the spatial resolution.
d) The single pattern of (a) after the blind patch network. The arcs of (c) appear at the same azimuth, with (110)
and (200) (arrows) separated. The network was not shown the neighbors used in (c).
e,f) The same position in scan 2 and in scan 6, standard analysis beside blind patch. After six scans the arcs are
broader and weaker but still plain in the blind-patch pattern.}
\end{figure}

Two measurements over the whole scan confirm what Figure~2 shows for one position. First, we compared each pattern of
the first scan with the average of standard patterns at the same position in the second scan, whose noise is
unrelated. One blind-patch pattern agrees with the second scan as well as the average of 25 standard patterns
(correlation 0.62 and 0.61), and one standard pattern agrees much less (0.20) (Figure~S6, Supporting Information). Second, we
asked in how many patterns the (200) arcs exceed the noise by a factor of five, the Rose criterion for a visible
feature. This is the case in 50\% of the standard patterns and in 90\% of the blind-patch
patterns (Figure~S7, Supporting Information). In both tests the network gains as much as averaging over many positions, and it keeps the resolution of the scan.

The arcs remain visible as the dose accumulates (Figure~2e,f). By the sixth scan the strength of the (200) arcs has
fallen to about half of its initial value (Figure~S8, Supporting Information), and the arcs in the blind-patch patterns are weaker and broader,
while their direction changes little, by \ang{3} to \ang{6} over the series. This suggests that the beam breaks up the crystals in place rather than turning the microfibrils, so a map of direction can still be made after several scans.

\subsection{Standard analysis of denoised patterns}

The denoised patterns can be analyzed directly with standard peak finding (\textbf{Figure~3}). A denoised pattern is most useful when the usual analysis can be applied to it, so we applied the template-matching peak
finder of py4DSTEM\cite{py4dstem} to both sets of patterns with the same settings (Figure~S9, Supporting Information). Peak finding assumes neither the radius of a ring nor the symmetry of the pattern, and it
is therefore a general way to turn a scan into a map. For each pattern we asked whether the two brightest peaks
form a pair on opposite sides of the center, on one of the two cellulose rings. Where they did, the direction of the
pair was assigned to that position; where they did not, the position was left empty.

\begin{figure}[tbp]\centering\fig[0.92\textwidth]{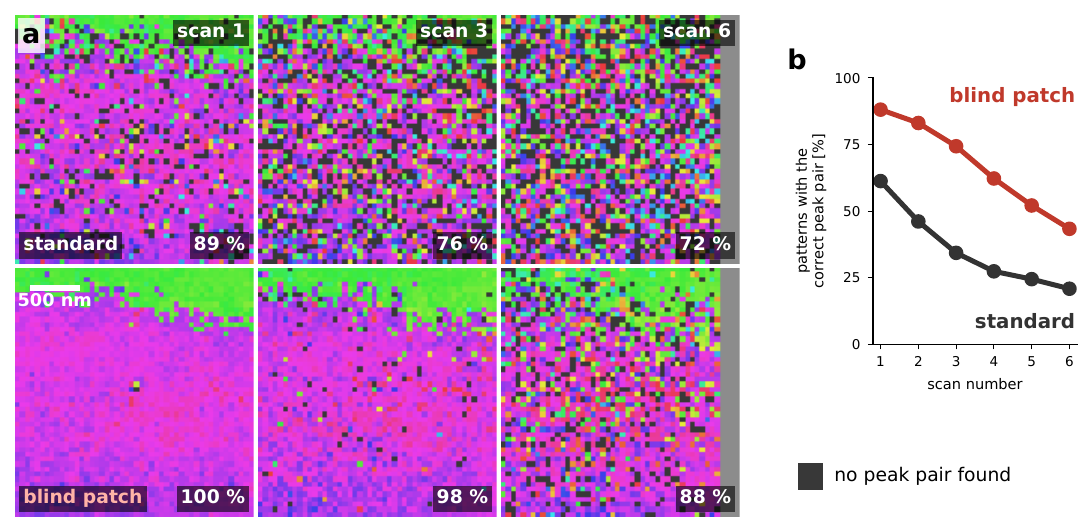}
\caption{Standard peak finding on standard patterns and on blind-patch patterns.
The same area was scanned six times under the same conditions ($50\times48$ positions, step 50\,nm); scans 2 to 6
were moved onto the raster of scan 1 by the measured drift (light gray strip: no pattern after this correction).
a) Microfibril direction maps made by peak finding, one pattern per position, no averaging over positions. In every pattern
a standard peak finder (py4DSTEM, template matching, the same settings for all patterns) returns up to six peaks. If
the two brightest are a pair on opposite sides of the center, on the (110) or the (200) ring, the position is
colored by the direction of that pair (colors as in Figure 4); if not, it is left dark gray. The number in each
map is the share of patterns with such a pair, right or wrong. Top row: standard patterns, scans 1, 3 and 6. The two
layers can be made out in scan 1 through holes and wrong directions, and are lost by scan 6. Bottom row: blind-patch
patterns of the same scans. Every pattern of scan 1 gives a pair, the map is smooth and the line between the layers is
sharp; in scan 6 the layers are still plain. Scale bar 500\,nm.
b) Share of all patterns of a scan (about 2400) in which the pair is correct, against scan number. A pair is correct
when its direction lies within 10$^\circ$ of the reference, the mean direction of the standard pairs of the 24
neighboring positions in scan 1. Standard patterns: 61\% in scan 1, 21\% in scan 6. Blind-patch patterns: 88\% and
43\%. The reference is made from standard patterns, which favors them.}
\end{figure}

With standard patterns, peak finding gives a map with many holes and false directions (Figure~3a, top). The cellulose reflections are detected in 61\% of the patterns of the first scan, and in the others the two brightest peaks
are noise, or no pair is found at all; this count does not yet consider how reliable an individual peak is in a pattern that often resembles noise (Figure~2b). Where the reflections are detected in the first scan, the direction found at the same position in the
second scan differs from it by \ang{7.5} (median). The two layers of the wall can be recognized, but the boundary between them cannot be
traced. By the sixth scan the reflections are detected in 21\% of the patterns, and the layers are lost.

With blind-patch patterns, the same peak finder gives a continuous map (Figure~3a, bottom). The reflections are detected in 88\% of the patterns of the first scan, the direction found in the second scan differs by \ang{4.2}, and the boundary between the
layers is a sharp line. The gain of the network is mainly in
detection: where both scans give the correct reflections, the two directions agree about equally well for
standard and blind-patch patterns (\ang{4.0} and \ang{3.6}), but the standard patterns give them far
less often. In the sixth scan the reflections are still detected in 43\% of the patterns, twice
as often as with standard patterns, and both layers remain visible (Figure~3b). Here, a pattern counts as detected
when its two brightest peaks form a pair within \ang{10} of the local direction, and the reference direction was made from standard patterns, which
favors them. Standard patterns reach the result of single blind-patch patterns only when neighboring scan positions are
averaged: one blind-patch pattern lies between the average of a cross of five positions and that of a block of
$3\times3$ positions (Figure~S10, Supporting Information). In other words, to obtain a similar map without the
network, the scan would have to be binned by about $3\times3$, which turns the 50\,nm step into a pixel of 150\,nm.

A fit that assumes more about the pattern is more forgiving. When the direction is taken from the two-fold modulation
of the intensity around the (200) ring,\cite{bunk2009} standard patterns give a usable direction at most positions, and the
difference between the first and the second scan is \ang{6.0}, against \ang{3.5} for blind-patch
patterns (Figure~S11, Supporting Information). This robustness comes from reducing each pattern to a single number at a chosen radius, and the reduction carries its own assumptions. The fit has to be told the ring radius and the symmetry, it returns
one direction even where a pattern contains two, and it reads any two-fold anisotropy at that radius as a reflection, whether it comes from the crystalline microfibrils, from an oriented amorphous background or from a residual distortion of the pattern. The two approaches therefore complement each other: standard patterns are sufficient for averages and for strongly constrained fits, and the network helps most when single patterns are to be analyzed without such assumptions, or when the assumptions themselves are to be checked.

\subsection{Layers, boundary and overlap in the cell wall}

The map of the microfibril direction shows two layers of the wall (\textbf{Figure~4}a). The direction was taken perpendicular
to the (200) arcs of each blind-patch pattern, one pattern per position, without averaging. In the upper layer the
microfibrils run in one direction and in the lower layer in another, and the two directions cross at about \ang{80}.
Within each layer the direction changes slowly, by a few degrees over hundreds of nanometers. The map repeats in the second scan, with a median difference of \ang{3.5} per position. Finer variations from one position to the next do not
repeat between the scans and are noise, and we do not interpret them. We note that the rotation between
the scan axes and the detector axes was not calibrated, so the directions on the map are correct relative to
each other, but the whole set may be turned by a common angle with respect to the image.

\begin{figure}[tbp]\centering\fig[0.86\textwidth]{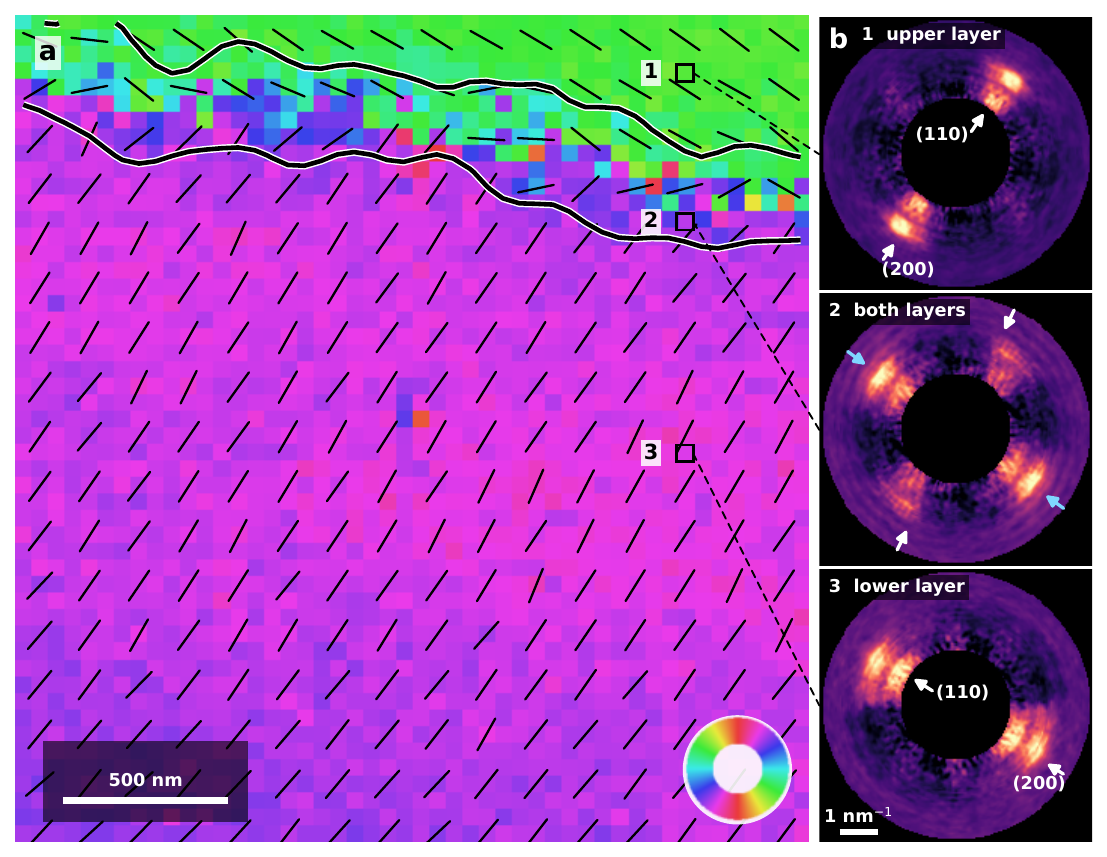}
\caption{Microfibril direction in the cell wall, one pattern per position.
a) Microfibril direction in scan 1 from blind-patch patterns, $50\times48$ positions at a step of 50\,nm, no averaging over
positions. The direction is taken perpendicular to the (200) arcs of each pattern. Color and sticks show the same
quantity; a stick is drawn at every third position. The ring at the lower right is the color key: a microfibril
that points from its center to a point of the ring has the color of that point. Where a pattern contains the arcs
of both layers, color and stick follow the stronger pair. Two layers are seen, green (top) and magenta (bottom), whose microfibrils
cross at about 80$^\circ$. Inside the black line single patterns show the arcs of both layers at once (186 patterns; the
line is the smoothed outline of the region where about 30\% or more of the neighboring patterns do so). The numbered
squares mark the three positions of (b); each is one scan position. Scale bar 500\,nm.
b) Blind-patch patterns of the three single positions, without averaging over neighboring positions: 1, upper layer; 2, both layers; 3,
lower layer. In patterns 1 and 3 the arrows mark the (200) arcs and, inside them, the (110) arcs, both present in the
single pattern. In pattern 2 the white arrows mark the (200) arcs of the upper layer and the blue arrows those of the
lower layer; the two pairs lie 100$^\circ$ apart (80$^\circ$ between the microfibril axes). Color scale as in Figure 2; scale bar 1\,nm$^{-1}$.
The map repeats in a second scan of the same area: the direction at a position differs by 3.5$^\circ$ between scan 1
and scan 2 (median over all positions) against 6.0$^\circ$ for the standard analysis of the same patterns (Figure~S11, Supporting Information).
The rotation between the scan and the detector axes was not calibrated; the sticks are drawn as if there were none.}
\end{figure}

Between the two layers lies a band in which single patterns contain the reflections of both (Figure~4b). In these
patterns two pairs of (200) arcs are seen, \ang{100} apart, at the azimuths of the two layers. There are 186 such
patterns, and they form a continuous band along the boundary, on average about four scan positions (200\,nm) wide. The probe is
about 10\,nm wide and cannot cover two regions that lie side by side, so in this band the beam must pass through both sets of
microfibrils, one above the other. This is expected where the interface between the layers is inclined to the
section, as it is when a section cuts through the curved, concentric layers of a cell wall: over a few hundred
nanometers the thickness of the section then contains both layers.
The intensities of the two layers support this picture. Across the boundary the (200) intensity of the upper layer
falls and that of the lower layer rises along a straight ramp about 600\,nm wide, in standard and in blind-patch
patterns alike and in both scans (Figure~S15, Supporting Information). For a section about 200\,nm thick this
corresponds to an interface inclined by about \ang{18} to the plane of the section, as a cut along the side
of a layered cell wall would give (Figures~S16 and S17, Supporting Information).

The microfibrils of a layer share one direction, but each is turned differently about its own axis, as the inner
reflections show. The (110) arcs are present in single patterns throughout both layers (Figure~4b), and the direction read from them alone
agrees with that from (200) (Figures~S12 and~S13, Supporting Information). The ratio of the (110) and (200) intensities is close to that of the summed
pattern at all positions. If the microfibrils of a region shared one rotation about their axis, one of the two
reflections would dominate there. The microfibrils of a layer are therefore aligned in direction but turned at random
about their axes, down to the scale of one scan position.

\subsection{A structural model of the two layers}

To verify this interpretation, we built a three-dimensional structural model of the scanned volume and simulated its
diffraction with abTEM\cite{abtem} (\textbf{Figure~5}). The model is made of cellulose only, because the patterns do not contain
enough information about the surrounding matrix, and the matrix is not needed to describe the texture of the
cellulose. Two layers of parallel microfibrils meet at an interface that is inclined to the section, so that in a band along the measured boundary one layer lies over the other (Figure~5a); which way the interface is inclined is not
known.
For three positions, in the upper layer, in the overlap and in the lower layer, columns of the specimen were built
from atoms. Each column is filled with rods of cellulose I$\beta$ 3.5\,nm across, each turned at random about its
axis, with a spread of directions around that of its layer (Figure~5b).

\begin{figure}[tbp]\centering\fig[\textwidth]{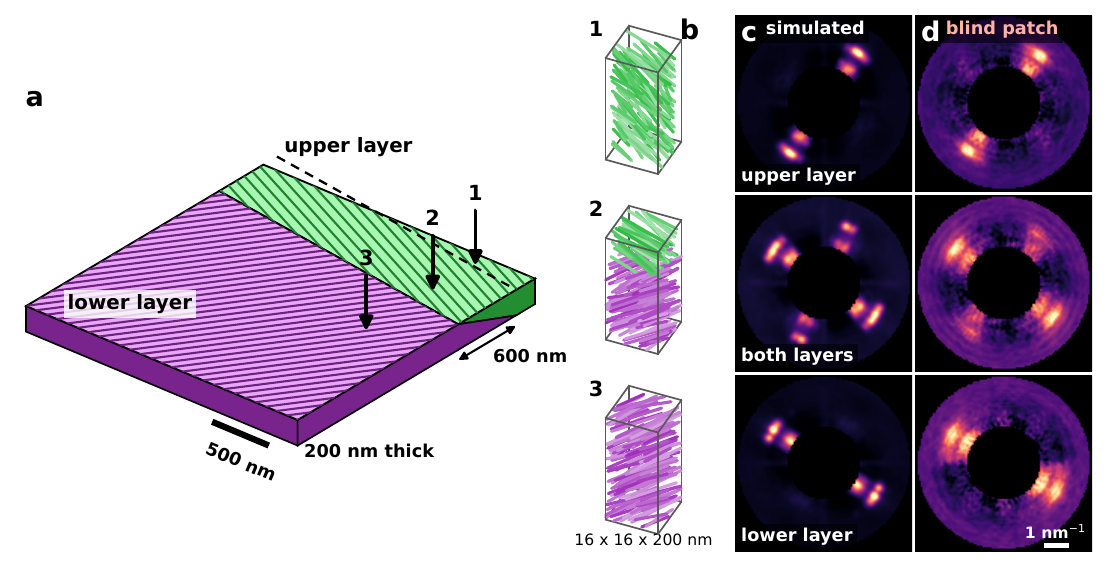}
\caption{The volume behind the map, and its simulation.
a) Model of the scanned area that follows from Figure 4: one section in which two layers of parallel microfibrils
meet at an inclined interface. The lines on each layer give the mean microfibril direction of that
layer in the map. The interface reaches the lower face of the section at the dashed line, and between this line and
the edge of the upper layer the beam passes through both layers. Arrows 1 to 3 mark the three positions of Figure 4b, where the beam passes through the upper
layer, through both layers, and through the lower layer. Which way the interface is inclined cannot be read from a projection;
it is drawn, not measured. The model is drawn to scale with the measured parameters: a section 200\,nm thick, a band 600\,nm wide in which both layers are in the beam, and hence an interface at \ang{18} to the section. Scale bar 500\,nm.
b) The specimen columns that were simulated at the three positions, built from atoms: rods of cellulose I$\beta$
3.5\,nm across in a box of $16\times16$\,nm, 200\,nm thick (height drawn compressed). Every rod is drawn at its place
and direction; color gives the layer and shade the turn of the rod about its own axis, which is random. The rods of
a layer scatter by 8$^\circ$ (standard deviation) around its direction. In column 2 the upper 30\% of the thickness
belongs to the upper layer, the share of the (200) intensity it gives in the measured pattern.
c) Multislice simulation (abTEM, 300\,kV) of the diffraction of these columns, mean of six columns per position,
without noise and on the scale of the detector.
d) The measured blind-patch patterns at the three positions. The simulation reproduces the azimuth of the arcs, the
(110) arcs inside (200), and the two crossed pairs of arcs of position 2. The simulated arcs are more spotty than the measured ones: six columns hold fewer microfibrils than the probe illuminates. Scale bar 1\,nm$^{-1}$, the same for (c) and (d).
}
\end{figure}

The simulated patterns reproduce the measured ones at all three positions (Figure~5c,d). They show the arcs at the
measured azimuth, the (110) arcs inside (200), and the two crossed pairs of arcs in the overlap. In the overlap the
measured intensities are matched when the upper layer makes up about 30\% of the thickness, close to the one third that the ramp of Figure~S15 gives at this position. Two crossed layers of
microfibrils without a preferred rotation thus explain the patterns of the whole region.

The width of the arcs gives an estimate of the order within a layer. In the simulation, perfectly parallel rods give
sharp (200) reflections about \ang{7} wide, and the reflections widen into arcs as the spread of rod directions
increases (Figure~S14, Supporting Information). The measured arcs of the lower layer are about \ang{30} wide, which corresponds to a
spread of up to \ang{16} (standard deviation). This value includes the curvature and the twist of the microfibrils,
which widen the arcs in the same way. Single blind-patch patterns and the average of standard patterns give the same
width, so the network does not noticeably broaden the arcs. A layer that looks uniform in the map is thus far from a perfect
crystal within a single probe position.

\section{Conclusion}

In summary, we adapted a self-supervised network with a hidden patch to low-dose 4D-STEM data from a detector that
shares charge between pixels, and we used it to map the cellulose of a plant cell wall from single diffraction
patterns. The patch is chosen from the measured noise correlation of the detector, and the network needs only the
scan itself. Standard peak finding detects the cellulose reflections in six of ten single patterns before denoising and in
nearly nine of ten after it. The resulting map shows two layers of microfibrils that cross at about \ang{80},
a band where one layer lies over the other, and microfibrils that are turned at random about their axes. A simple model of two crossed layers is consistent with the patterns, with a spread of microfibril
directions of up to about \ang{15} within a layer. More broadly, the same procedure can be applied to other fiber composites and
beam-sensitive crystals, and to other counting detectors, whenever the diffraction features are wider than the range
over which the detector shares charge. The code is openly available as the Python package
\texttt{denoise4dstem}.\cite{denoise4dstem}

\section{Experimental Section}

\run{Specimen.}
Oat husk (Lantm\"annen, Sweden) was prepared as described previously.\cite{nero2025} It was dehydrated in a graded
ethanol series, embedded in LR White resin and polymerized at 60\,$^\circ$C for 24\,h. Sections about 200\,nm thick
were cut at room temperature with a diamond knife and collected on carbon-coated copper grids.
\run{4D-STEM.}
Data were recorded in STEM mode at 300\,kV on a Titan Themis microscope (Thermo Fisher Scientific) with a convergence semi-angle of 0.09\,mrad, a current
of 2\,pA and a nominal camera length of 360\,mm, on a Medipix3 quad detector (CheeTah, Amsterdam Scientific
Instruments). The probe was scanned in steps of 50\,nm with a dwell time of 5\,ms, and the same area was scanned six
times. After removal of the flyback positions a scan has $50\times48$ positions. Current and dwell time give about
62\,000 electrons per position and scan. Averaged over the scanned area this is 0.25\,\eA\ per scan. The probe is
about 10\,nm wide at this convergence angle, much smaller than the step, so the dose inside the probe is higher, in
the range of a few (1 to 3) \eA\ per scan: for an ideal probe, 84\% of the electrons fall within the first Airy
disc, 27\,nm across, at a mean of 0.9\,\eA, and the mean within the full width at half maximum, 11\,nm, is 3\,\eA. We therefore give the dose as the number of the scan. A pattern holds 333\,000
counts on average, 5.3 per electron. The reciprocal-space calibration, 0.0383\,nm$^{-1}$ per pixel, was taken from
four rings of a gold cross-grating recorded at the same nominal settings. Only scale bars depend on it.

\run{Preparation of the patterns.}
The gaps between the four chips of the detector were corrected by inserting the four missing rows and columns of
pixels and spreading the counts of the wide pixels at the chip edges over the pixels they cover. Hot pixels, more
than six times above their $3\times3$ median in the mean pattern, were set to zero. The flyback positions were identified from the jump of the
direct beam on the detector between scan lines and removed. The center of each pattern was taken as the center of
mass of the direct beam, and the patterns were centered by integer shifts, so that no counts were interpolated. The
seam between the chips was filled in every pattern from its surroundings. Scans 2 to 6 were moved onto the
raster of scan 1 by the measured drift, at most four scan positions. Each pattern was unrolled to a polar grid
(radius 36 to 103 pixels in steps of one pixel, azimuth in steps of \ang{2}) by a mapping that preserves the counts:
each detector pixel was divided into $4\times4$ parts, and each part was assigned to the nearest polar bin. In the standard treatment, the
azimuthal median at each radius is subtracted, which removes the smooth background of the matrix and of inelastic
scattering, and the result is divided by its standard deviation. In the figures, the standard pattern is in addition
smoothed with a Gaussian filter of 2 pixels. Blind-patch patterns are the output of the network after the same
background step, without smoothing.

\run{Noise correlation and blind-patch network.}
The range of the noise correlation was measured on the data. The counts of each pattern were divided at random into
two halves, and the covariance between the halves was calculated as a function of the offset between pixels. The
same covariance between a pattern and the next pattern of the scan, which share the specimen but no electron, served
as a control. On an ideal counting detector the covariance is zero at every offset. Here it extends over two radial
and one azimuthal bin of the polar grid, and the hidden patch was therefore set to $7\times3$ bins around the target.
The network has seven dilated convolutional layers (64 channels, about 222\,000 parameters, receptive field 45 bins)
with circular padding in azimuth and edge replication in radius. In every pass through the network the odd azimuthal harmonics of the output are set to zero, the symmetry under a
rotation of \ang{180} expected for diffraction from a thin specimen. A denoised pattern is assembled from several
passes with different hidden patches and is therefore not exactly symmetric; it is symmetrized before peak finding
and display, as described below. In training, a
grid of target pixels with a spacing of eight bins is drawn at a random offset. The patch around each target is
replaced by the same region of another pattern, turned by a random angle, so that the hidden values carry the
statistics of the data and no information about the target. The loss is the squared difference between the output
and the measured value at the targets. The network was trained with the Adam optimizer for 30 epochs of four passes
over the patterns, with a learning rate of $2\times10^{-3}$ that decreased along a cosine schedule, in batches of 32
patterns, and each batch was turned by a random angle. In use, the 64 offsets of the grid are applied in turn, so that every pixel
is predicted with its own patch hidden. The patterns of the even and odd scan rows were denoised by two networks,
each trained on the other rows, so that no pattern was seen in training by the network that denoised it. A scan
takes about 15 minutes on one graphics card (NVIDIA RTX 4080). For Noise2Noise with two exposures, the same network was trained to predict the standard pattern of the next scan at the same position. For Noise2Noise with a binomial split, the same network was trained to predict one
random half of a pattern from the other. The three networks share the architecture, the symmetry of the output, the
optimizer and the learning-rate schedule, and differ in the training target.

\run{Peak finding.}
For peak finding and for display, each polar pattern was mapped back to the detector grid and averaged with its
copy rotated by \ang{180}. This was done for all patterns, standard and denoised, so that the symmetry favors
neither. Peaks were found with the template-matching routine of py4DSTEM\cite{py4dstem} (\texttt{find\_Bragg\_disks}),
with the same settings for all patterns, and the patterns were not smoothed beforehand. Because the reflections are
arcs and no vacuum probe was recorded, the template was a synthetic one, the difference of two Gaussians of 3 and 6
pixels. The cross-correlation was smoothed with a Gaussian of 2 pixels, and peaks were kept when they reached 30\%
of the brightest peak of the pattern and lay at least 12 pixels apart, with polynomial subpixel refinement; at most
six peaks were kept per pattern. The two brightest peaks were taken as a pair when they lay at the
same radius within 5 pixels, on the (110) or the (200) ring, and on opposite sides of the center within \ang{20}. A
pattern was counted as detected when the direction of its pair lay within \ang{10} of the reference direction, the
mean direction of the pairs found in the standard patterns of the 24 neighboring positions in scan 1.

\run{Direction, repeatability and visibility.}
For the ring fit, the direction of a pattern was taken from the phase of the second Fourier coefficient of the
intensity around the (200) ring, within 5 pixels of its radius. The microfibril direction is perpendicular to it.
The repeatability of a quantity is the median over all positions of its difference between scan 1 and scan 2. The
agreement of single patterns with the second scan is the Pearson correlation, pixel by pixel, between a pattern of
scan 1 and the average of standard patterns of scan 2 at the same position. For the Rose criterion, the signal is
the mean intensity in windows of $\pm\ang{20}$ on the (200) arcs minus that in the same windows \ang{90}
away. The noise is the spread, over all positions, of the difference between two windows at $+\ang{45}$ and
$-\ang{45}$ from the arcs, which contain no reflection. The position of the arcs was taken from the standard
patterns of the 24 neighboring positions, so that no pattern defines its own windows. A pattern was counted
as showing both layers when the (200) arcs of each layer, in windows of $\pm\ang{12}$ at the azimuth of
that layer, exceeded the noise by a factor of five. The rotation between the scan and the detector was not
calibrated; directions are given in the frame of the detector.

\run{Multislice simulation.}
Diffraction patterns were calculated with abTEM\cite{abtem} (300\,kV, plane wave, slices of 2\,\AA, a grid of
$384\times384$ points over $16\times16$\,nm). A column of the specimen is 200\,nm thick and is filled with rods of
cellulose I$\beta$,\cite{nishiyama2002} 3.5\,nm across, that lie in the plane of the section. Each rod is turned
about its own axis by a random angle, and its axis is tilted in the plane by an angle drawn from a normal
distribution. The standard deviation of this distribution is \ang{8} in Figure~5 and was varied between \ang{0} and
\ang{24} for the estimate of the disorder; in the perfect crystal all rods also share one rotation about
their axis. In the column of the overlap, the upper 30\% of the thickness has the
direction of the upper layer. The calculated intensity was brought to the scale of the detector, convolved with the
measured disc of the direct beam, and averaged over six columns.

\run{Software.}
The networks were written in PyTorch (version 2.6). Peak finding used py4DSTEM (version 0.14), and the simulations abTEM
1.0.9.

\section*{Acknowledgements}
This work was funded by the Carl Trygger Foundation for Scientific Research (Carl Tryggers Stiftelse f\"or
Vetenskaplig Forskning), grant CTS 25:4445. D.K. is grateful to Lothar Houben for many insightful and
fruitful discussions on 4D-STEM and its analysis, which helped to shape this work.

\section*{Funding}
Carl Trygger Foundation for Scientific Research (Carl Tryggers Stiftelse f\"or Vetenskaplig Forskning),
grant CTS 25:4445.

\section*{Conflict of Interest}
The authors declare no conflict of interest.

\section*{Data Availability Statement}
The data that support the findings of this study and the code that produces every figure and number are available
at \url{https://github.com/DanielKhaykelson/denoise-4dstem}.\cite{denoise4dstem}

\section*{Supporting Information}
Supporting Information is appended to this manuscript.
\clearpage
\setcounter{figure}{0}\setcounter{table}{0}
\renewcommand{\thefigure}{S\arabic{figure}}
\renewcommand{\thetable}{S\arabic{table}}

\begin{center}{\Large\bfseries Supporting Information}\\[8pt]
{\large\bfseries Mapping Cellulose in the Plant Cell Wall by Self-Supervised Denoising of Low-Dose 4D-STEM}\\[6pt]
Daniel Khaykelson*, Mathias Nero, Tom Willhammar*\end{center}

\begin{figure}[h]
\centering\fig[.62\textwidth]{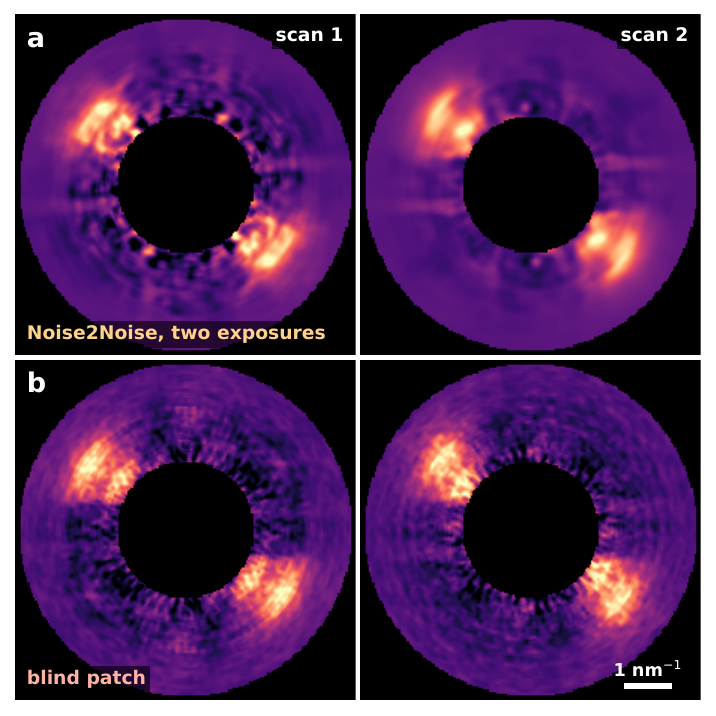}
\caption{\textbf{The second exposure records a changed specimen.} One position in scan~1 and in scan~2, two
consecutive exposures of the same area; one color scale per row. a) Noise2Noise with two exposures: the
pattern of each scan was trained to predict the pattern of the next scan at the same position. b) Blind patch, each scan
on its own. In the second scan the arcs are weaker and more diffuse. Averaged over the lower layer (1344 positions,
standard patterns), the arcs of scan~2 have 88\% of the (110) and 79\% of the (200) strength of scan~1. Training
with two exposures therefore needs twice the dose and takes a specimen that has already changed as its target.}
\label{fig:S_twoscans}
\end{figure}

\section*{Supporting Note 1: charge sharing and the size of the hidden patch}

\begin{figure}[h]
\centering\fig{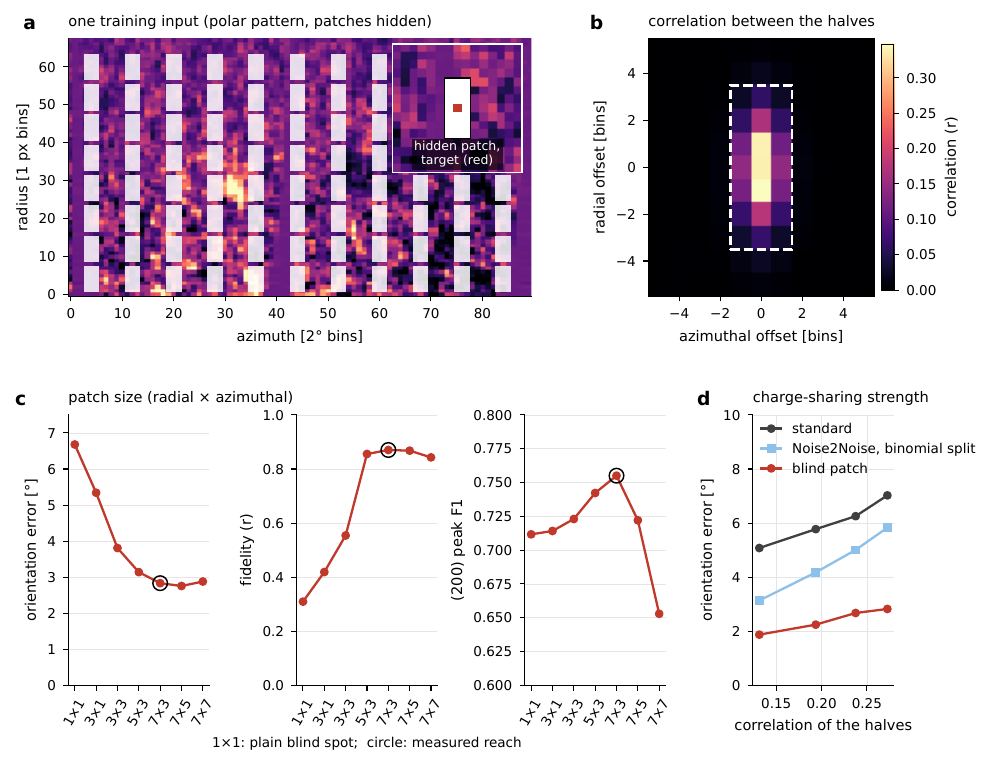}
\caption{\textbf{The blind-patch network.} a) One training input, a polar pattern after the standard background
step, in which a set of patches is hidden (white); the network predicts the center pixel of each patch from the rest
of the pattern (inset, target in red). Each patch covers the pixels that can share electrons with its center.
b) Correlation between the two random halves of the patterns of scan~1 as a function of the offset in radial and
azimuthal bins; the rectangle marks the hidden patch. c) Simulation with charge sharing: orientation error, fidelity
and F1 score of the (200) peaks as a function of patch size; $1\times1$ is a plain blind spot. d) Simulation:
orientation error of the standard pattern, of Noise2Noise with a binomial split and of the blind patch as a function of the
strength of charge sharing, given as the correlation between the two halves.}
\label{fig:blind}
\end{figure}

\paragraph{Measurement.}
An electron that deposits charge in several pixels gives several counts. When the counts of a pattern are divided at
random into two halves, counts of one electron go to both halves, and the halves are no longer independent once
pixels are binned or interpolated. We measured this on the raw patterns of scan~1. The counts of each pattern,
standardized by the mean pattern of the scan, were correlated between neighboring pixels, and between the two halves
after binning by $b\times b$ pixels. The same correlations between a pattern and the next pattern of the scan, which
share the specimen but no electron, were subtracted as a control, and the disc of the direct beam was left out
(Table~\ref{tab:cs}). For the size of the patch, the covariance between the two halves was calculated on the polar
grid as a function of the offset in radial and azimuthal bins (Figure~\ref{fig:blind}b). It extends over two radial
bins and one azimuthal bin, and the hidden patch of $7\times3$ bins covers it.

\paragraph{Simulated detector.}
To test the patch size and the effect of the strength of charge sharing (Figure~\ref{fig:blind}c,d), we simulated a
scan with a known answer. Diffraction patterns of cellulose were calculated by multislice simulation as described in
the Experimental Section, here for columns 100\,nm thick, and placed on a scan of $60\times48$ positions with three
domains of different microfibril direction, on the measured background of scan~1 and at its count level. Counts were
drawn from a Poisson distribution. In the detector with charge sharing, every electron gives one count in its own
pixel, one count in each of the four nearest pixels with a probability of 0.5, and one count in each of the four
diagonal pixels with a probability of 0.3, which is 4.2 counts per electron. The two probabilities were fitted to the
three correlations of scan~1 marked in Table~\ref{tab:cs}. The orientation error is the median difference between the
(200) direction of a denoised pattern and that of the noiseless pattern, the fidelity is their correlation, and F1
is the score of standard peak finding against the peaks of the noiseless pattern.

\begin{table}[h]\centering\small
\caption{\textbf{Charge sharing in scan~1 and in the two simulated detectors.} Correlation of the counts between
neighboring pixels, and between the two random halves of a pattern after $b\times b$ binning (380 pairs of patterns,
control subtracted). $^{a)}$The detector model was fitted to these three values.}
\label{tab:cs}
\begin{tabular}{lccccc}\toprule
& neighboring & \multicolumn{4}{c}{two halves after $b\times b$ binning} \\
& pixels & $1\times1$ & $2\times2$ & $4\times4$ & $8\times8$ \\\midrule
Scan~1 & 0.39$^{a)}$ & 0.00 & 0.33$^{a)}$ & 0.53$^{a)}$ & 0.59 \\
Simulation, charge sharing & 0.38 & 0.01 & 0.34 & 0.52 & 0.58 \\
Simulation, independent counts & 0.01 & 0.01 & 0.02 & 0.05 & 0.10 \\\bottomrule
\end{tabular}
\end{table}

\clearpage

\begin{figure}[h]
\centering\fig[.9\textwidth]{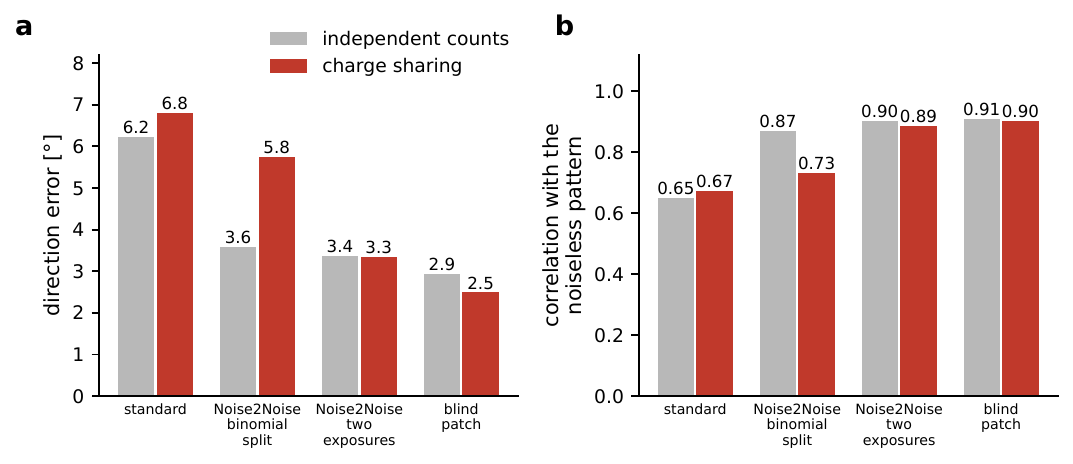}
\caption{\textbf{The binomial split with and without charge sharing (simulation).} The simulated scan of Supporting
Note~1 at the count level of scan~1, recorded with independent counts (gray) and with the charge-sharing detector
fitted to scan~1 (red). a) Error of the (200) direction against the noiseless pattern, median. b) Correlation with
the noiseless pattern. With independent counts, Noise2Noise with a binomial split is close to Noise2Noise with two exposures; with charge sharing
its error rises from \ang{3.6} to \ang{5.8}, while that of Noise2Noise with two exposures stays at \ang{3.4} and \ang{3.3}. Noise2Noise with two exposures (here a second noise realization of the same
specimen, without beam damage) and the blind patch are not affected. Each method is shown at the Gaussian
post-filter that gave its best peak finding; the three networks have the same architecture.}
\label{fig:S_simdet}
\end{figure}

\begin{figure}[h]
\centering\fig[.9\textwidth]{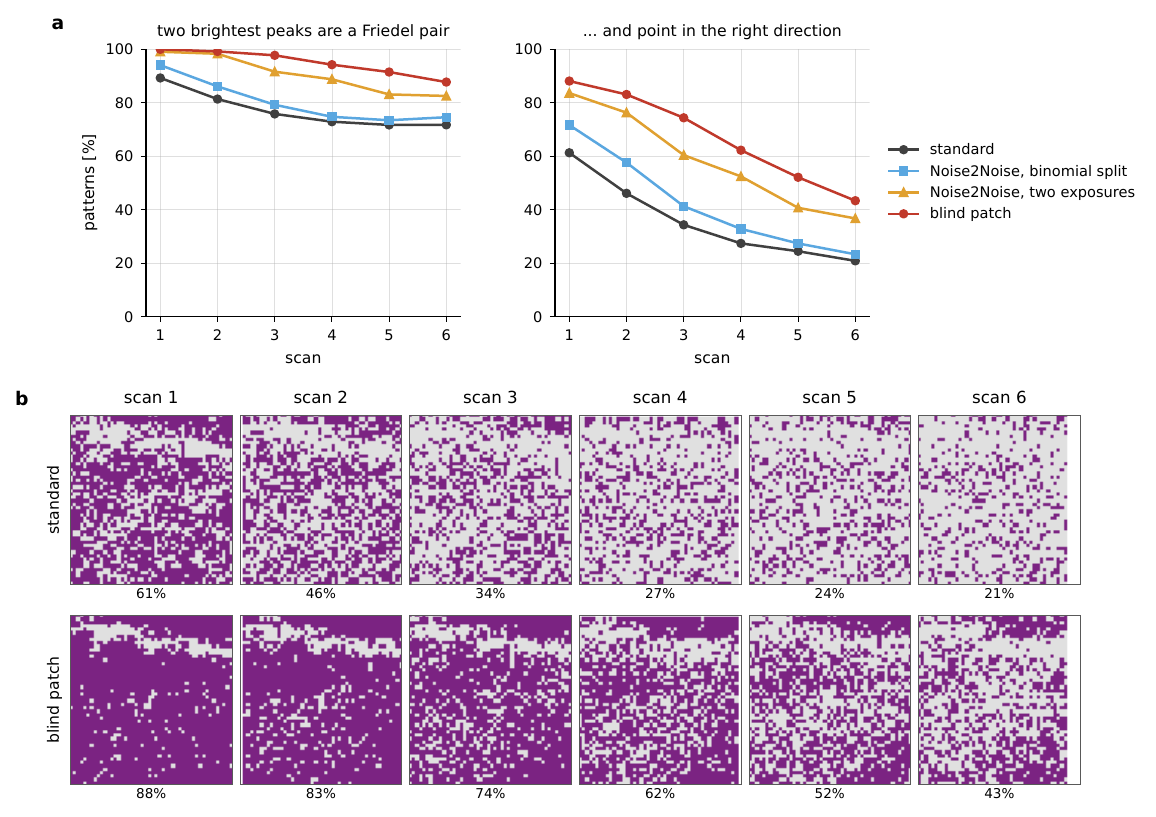}
\caption{\textbf{Peak finding over the six scans for the three ways of training.} a) Share of patterns in which the two brightest
peaks are a pair (left) and in which that pair is also correct (right; definition as in Figure~3b), for standard
patterns, Noise2Noise with a binomial split, Noise2Noise with two exposures and the blind patch; the three networks have the same architecture.
In scan~1 the pair is correct in 61\% of standard patterns, 72\% with the binomial split, 84\% with two exposures and 88\% with the blind patch. The binomial split gains moderately, consistent with the correlated counts of a
charge-sharing detector; Noise2Noise with two exposures comes close to the blind patch, at twice the dose. b) Positions with a correct pair (purple) in every scan, standard and blind patch; the
number is the share of all patterns; white: outside the area of that scan.}
\label{fig:S_py4series}
\end{figure}

\begin{figure}[h]
\centering\fig[.85\textwidth]{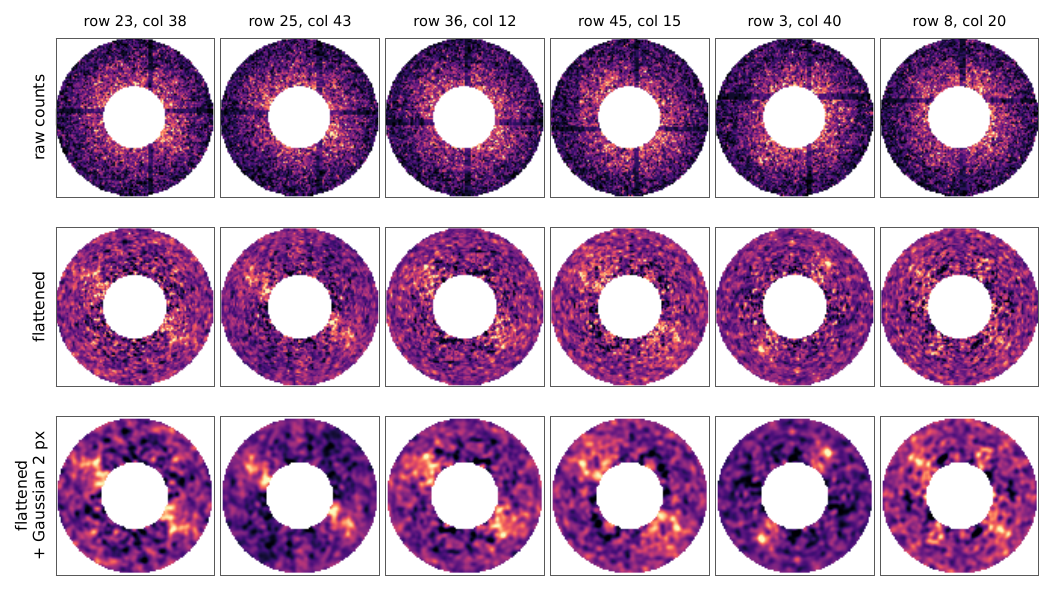}
\caption{\textbf{What the standard preparation of a pattern does.} Six single patterns of scan~1 (scan row and column
above each). Top: counts as recorded; the dark cross is the gap between the four chips. Middle: flattened, the median around
each ring subtracted, no smoothing. Bottom: flattened and smoothed
with a Gaussian of 2 pixels; this is the standard pattern shown in the figures. Peak finding uses the pattern without
this smoothing.}
\label{fig:S_rawflat}
\end{figure}

\begin{figure}[h]
\centering\fig[.9\textwidth]{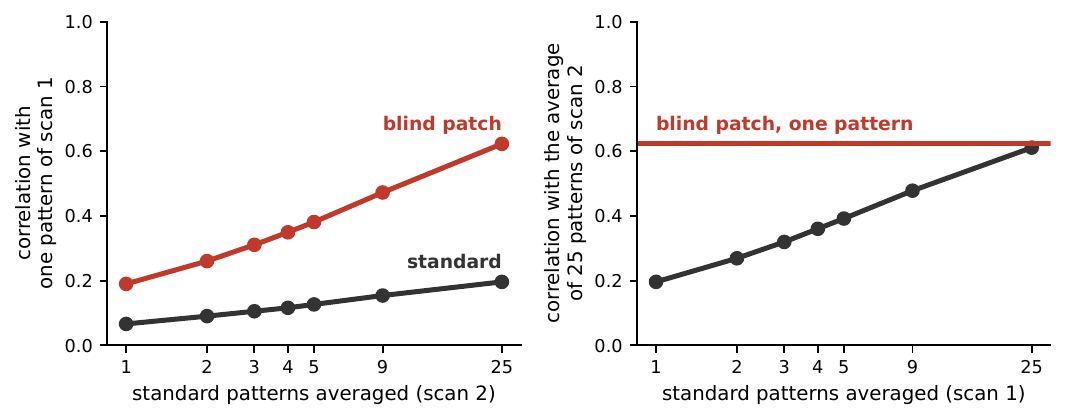}
\caption{\textbf{Standard against blind patch, pattern by pattern.} Scan~1 and scan~2 are separate exposures of
the same area, so their noise is unrelated. Left: Pearson correlation, pixel by pixel, between one pattern of scan~1
(blind patch, red; standard, black) and the average of $N$ standard patterns of scan~2 at the same position; median
over 1978 positions. Right: correlation between the average of $M$ standard patterns of scan~1 and the average of 25
standard patterns of scan~2; red line: one blind-patch pattern of scan~1 (0.62). It takes 25 averaged standard patterns
(0.61) to agree with the second scan as well as one blind-patch pattern; one standard pattern gives 0.20. Inside a layer
the pattern is nearly the same at every position, so the correlation mainly measures the noise left in a pattern, not detail that belongs to one position.}
\label{fig:S_patcorr}
\end{figure}

\begin{figure}[h]
\centering\fig[.9\textwidth]{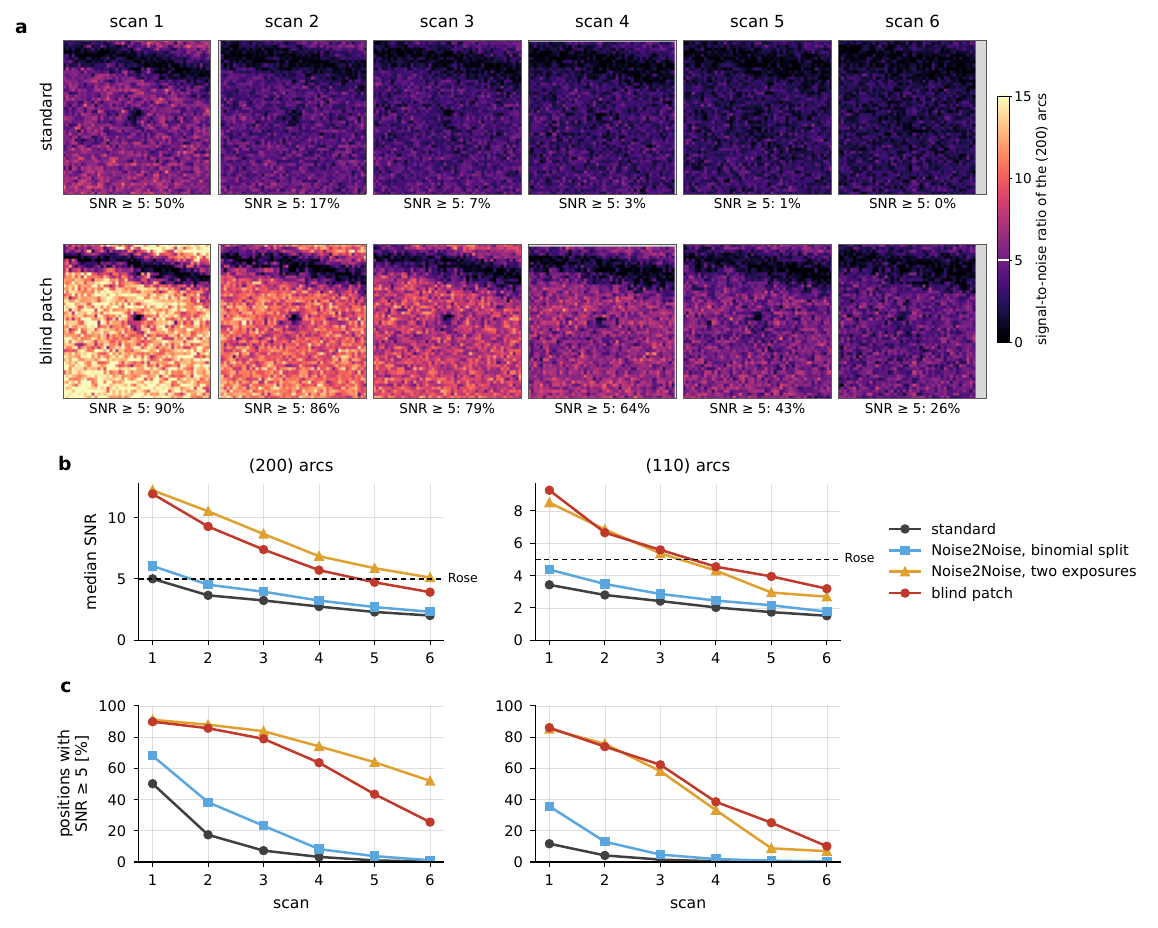}
\caption{\textbf{Are the arcs above the noise? Rose criterion.} The signal is the mean intensity in windows of $\pm$\ang{20} on the arcs minus that in the same windows
\ang{90} away; the noise is the scatter of the same difference taken between windows that see the same thing
($\pm$\ang{45} from the arcs). Where the arcs are is taken from the 24 neighboring standard patterns of scan~1, not
from the pattern itself. a) Signal-to-noise
ratio at every position in the six scans, standard and blind patch; below each map, the share of positions at or
above 5, the Rose criterion for a visible feature. b) Median signal-to-noise ratio against scan number for the (200)
and the (110) arcs. c) Share of positions at or above 5. In scan~1 the (200) arcs pass the criterion in 50\% of
standard patterns, 68\% with the binomial split, 91\% with two exposures and 90\% of blind-patch patterns.}
\label{fig:S_rose}
\end{figure}

\begin{figure}[h]
\centering\fig[.92\textwidth]{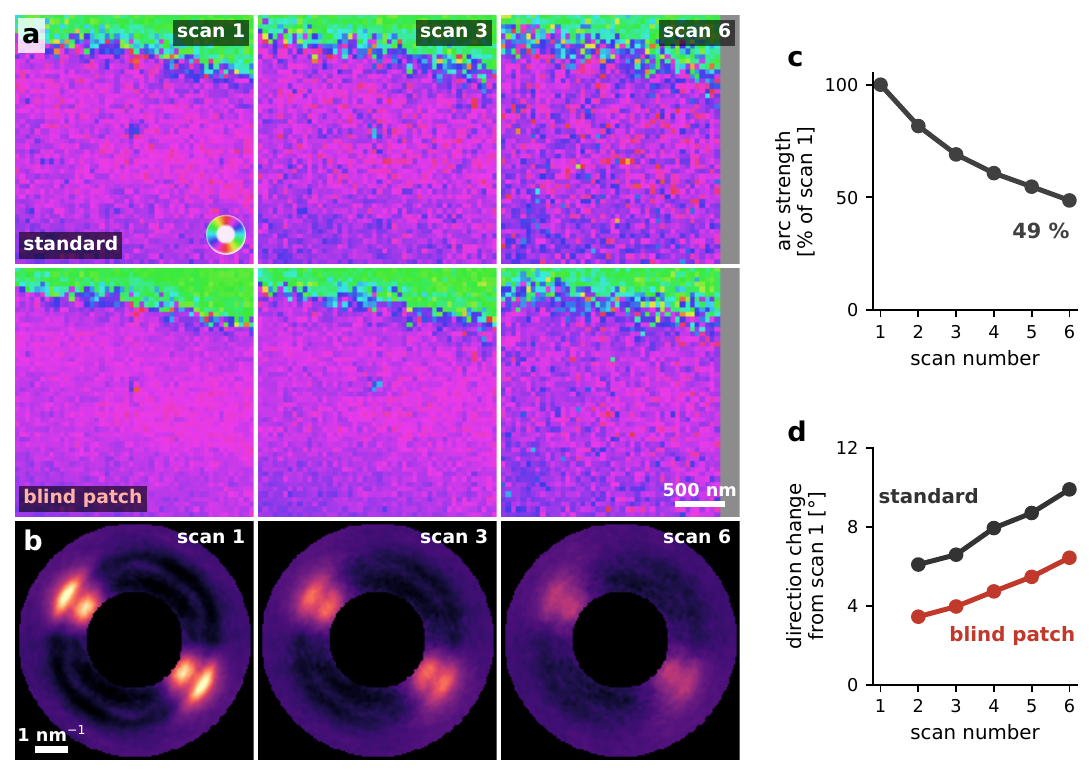}
\caption{\textbf{Dose series by the ring fit.} Here the direction of a pattern is the angle of the two-fold pattern of
the intensity around the (200) ring (second Fourier coefficient). The fit assumes the ring radius and the symmetry
and returns a direction for every pattern. a) Direction maps of scans 1, 3 and 6 from standard patterns (top) and
blind-patch patterns (bottom); gray: outside the area of scan~6. The color gives the microfibril direction; the ring is the key (each point of the ring has the color of the direction that points to it from the center). b) Standard patterns averaged over 1312 positions of the lower layer, one color scale.
c) Strength of the (200) arcs relative to scan~1, median over the positions, standard patterns; 49\% in scan~6.
d) Change of the direction at a position against scan~1 of the same analysis, median over the positions:
\ang{3.4} to \ang{6.4} with the blind patch, \ang{6.1} to \ang{9.9} with the standard patterns; unrelated directions
would give \ang{45}. The arcs fade and the direction stays, which is consistent with a beam that breaks up the crystals in place
without turning the microfibrils.}
\label{fig:S_dose}
\end{figure}

\begin{figure}[h]
\centering\fig[.9\textwidth]{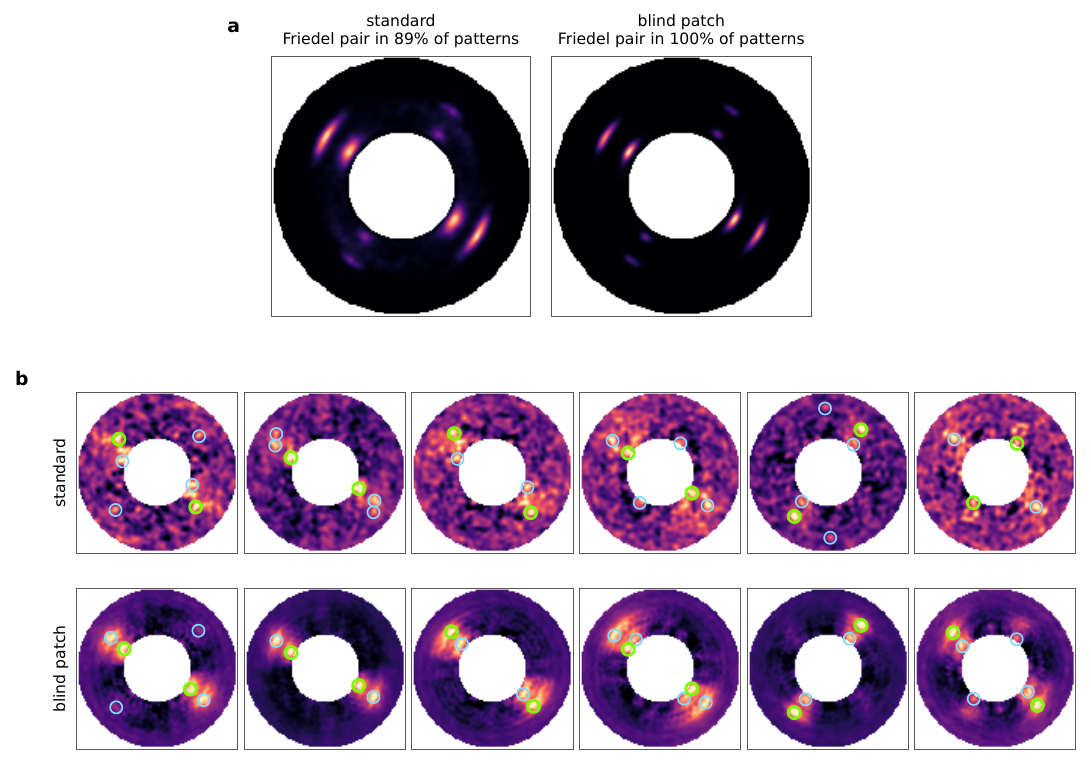}
\caption{\textbf{Peak finding in single patterns.} a) All peaks found in scan~1 added up on the detector, standard and blind patch; above, the share of patterns in
which the two brightest peaks are a pair on opposite sides of the center. b) Six single patterns, standard (top) and blind patch (bottom), with the peaks returned
by py4DSTEM (blue circles) and the two brightest (green). In standard patterns the brightest peaks are often noise; in blind-patch patterns they mostly sit on the arcs.}
\label{fig:S_py4dstem}
\end{figure}

\begin{figure}[h]
\centering\fig[.9\textwidth]{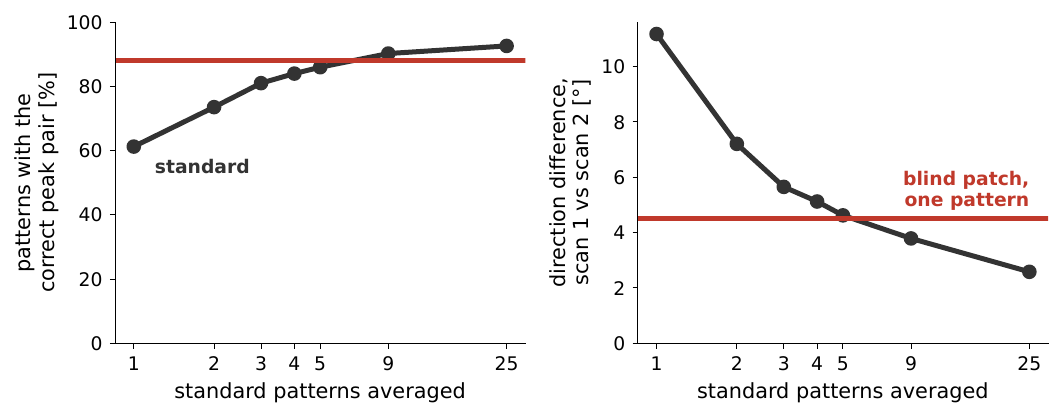}
\caption{\textbf{How many standard patterns equal one blind-patch pattern, by peak finding.} Standard patterns of scan~1
and scan~2 were averaged over $N$ neighboring scan positions ($N=1$; 2 and 3 in a row; $2\times2$; a cross of 5;
$3\times3$; $5\times5$) and analyzed like single patterns (py4DSTEM, as in Figure~3). Red line: single blind-patch
patterns, no averaging. Left: share of patterns with the correct pair of peaks. One blind-patch pattern (88\%) lies between
5 (86\%) and 9 (90\%) averaged standard patterns. Right: difference of the pair direction between scan~1 and scan~2,
median over the positions with a pair in both. One blind-patch pattern (\ang{4.5}) equals 5 averaged standard patterns
(\ang{4.6}); single standard patterns give \ang{11.2}. The reference direction is made from standard patterns, and
averaging smooths real structure in both scans alike; both favor the standard patterns. The median here runs over all positions with a pair, including incorrect pairs, so the values are larger than those in the main text, which count correct pairs only.}
\label{fig:S_match}
\end{figure}

\begin{figure}[h]
\centering\fig{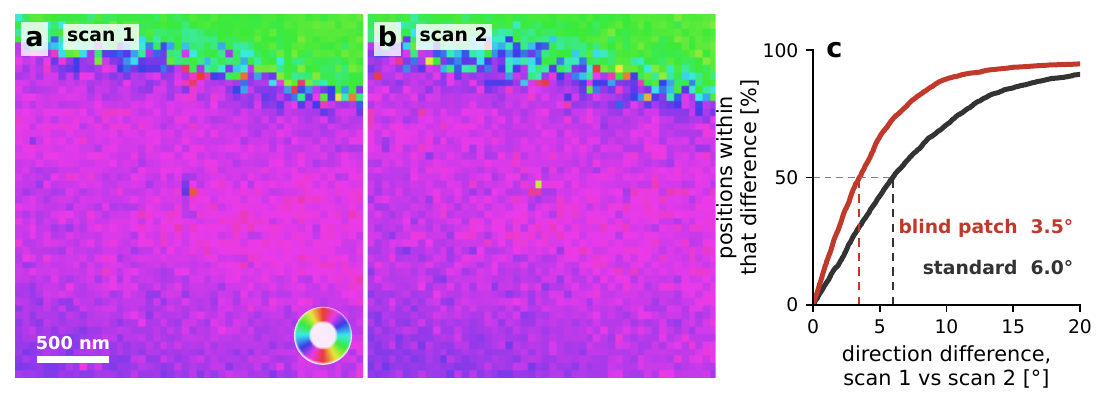}
\caption{\textbf{The microfibril direction map repeats in a second scan (ring fit).} a,b) Direction from blind-patch
patterns in scan~1 and in scan~2, two separate exposures of the same area. Colors as in Figure~S8. c) Difference of direction between the two
scans at each position: share of positions that differ by no more than the value on the horizontal axis. Half of the
positions differ by less than \ang{3.5} with the blind patch and \ang{6.0} with the standard patterns (dashed lines).
Scan~2 has already received the dose of scan~1, so part of the difference is beam damage. The variation of a few
degrees inside one layer does not repeat between the scans (correlation 0.12 for the blind patch and 0.04 for the
standard patterns after the smooth part, 200\,nm, is removed; 1280 positions of the lower layer), so we treat it as noise and do not interpret it as local structure.}
\label{fig:S_repeat}
\end{figure}

\begin{figure}[h]
\centering\fig{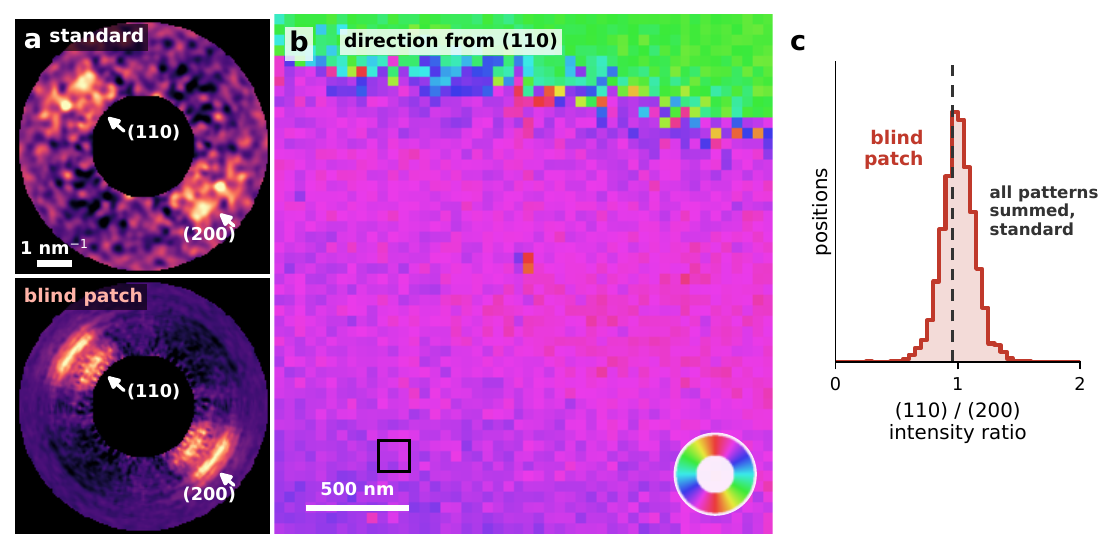}
\caption{\textbf{The inner (110) ring in single patterns.} a) One pattern by the standard analysis and after the blind
patch, with the (110) and (200) arcs marked; the position (box in b) is at the 90th percentile of (110) arc strength
in the lower layer. b) Microfibril direction from the (110) ring alone, blind-patch patterns; colors as in Figure~S8. c) Ratio of the (110) and
(200) arc intensities in blind-patch patterns, all positions with a value (median 1.00, interquartile range 0.17);
dashed line: the ratio of all standard patterns summed, without a network (0.96).}
\label{fig:S_110}
\end{figure}

\begin{figure}[h]
\centering\fig{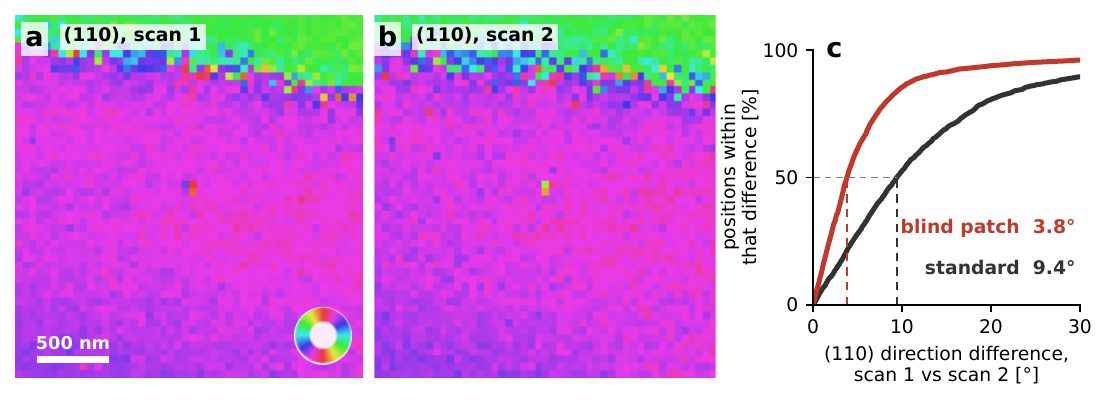}
\caption{\textbf{The direction from the (110) ring repeats in a second scan.} a,b) Direction from the (110) ring
of blind-patch patterns in scan~1 and scan~2; colors as in Figure~S8. c) Difference between the two scans at each position: share of positions
that differ by no more than the value on the horizontal axis; dashed lines at the medians, \ang{3.8} (blind patch)
and \ang{9.4} (standard).}
\label{fig:S_110rep}
\end{figure}

\begin{figure}[h]
\centering\fig{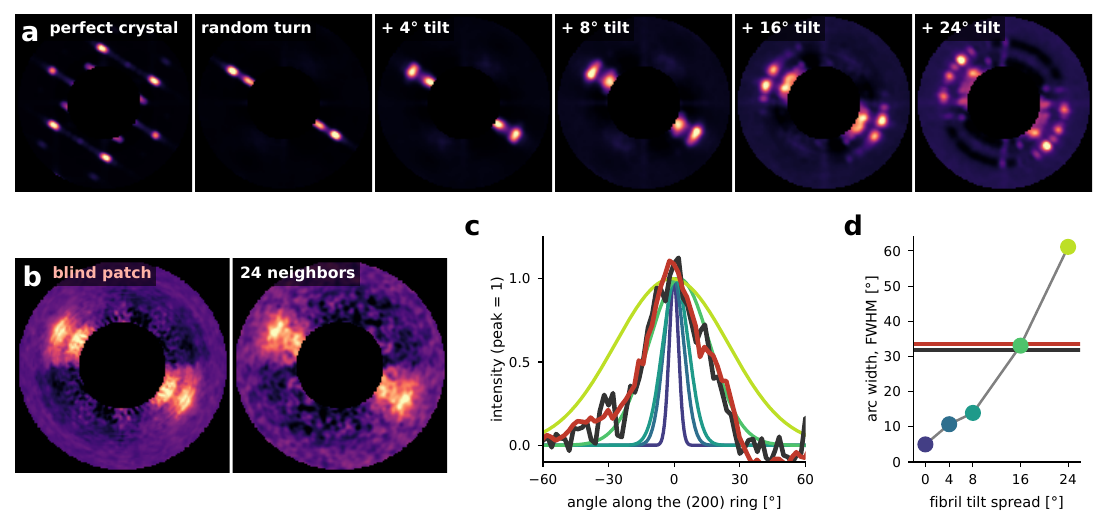}
\caption{\textbf{How much disorder the measured (200) arc needs.} a) Multislice simulations (abTEM, 300\,kV) of one
microfibril layer 200\,nm thick, built from rods of cellulose I$\beta$ 3.5\,nm across in a box of $16\times16$\,nm, mean
of six columns. From left to right: a perfect crystal (all rods in one orientation, (200) planes edge-on); rods
turned at random about their own axis; and, in addition, rod axes tilted in the plane of the section by a normal
distribution with a standard deviation of \ang{4}, \ang{8}, \ang{16} and \ang{24}. b) The measured lower layer at
position~3 of Figure~4: the single blind-patch pattern, and the average of the 24 neighboring standard patterns.
c) Intensity around the (200) ring, folded to \ang{180} and centered on the arc. Thin lines: Gaussian fits to the
simulations of (a), same colors as in (d); the simulated arcs of six columns are spotty, so their fits are drawn
and not the profiles. Thick lines: measured, blind-patch pattern (red) and standard average (black). d) Width of the
arc (full width at half maximum of the Gaussian fit) against the tilt spread; lines: the measured widths, \ang{34}
for the blind-patch pattern and \ang{32} for the standard average (median of 1344 single blind-patch patterns of the
lower layer: \ang{30}). The measurement is matched at a tilt spread of about \ang{16}; a perfect crystal gives spots
\ang{7} wide. The single blind-patch pattern is as wide as the average of standard patterns, so the network does not noticeably broaden the arcs. Only the tilt spread was varied; rod width, packing and tilt out of the plane were kept fixed.}
\label{fig:S_disorder}
\end{figure}

\begin{figure}[h]
\centering\fig[.9\textwidth]{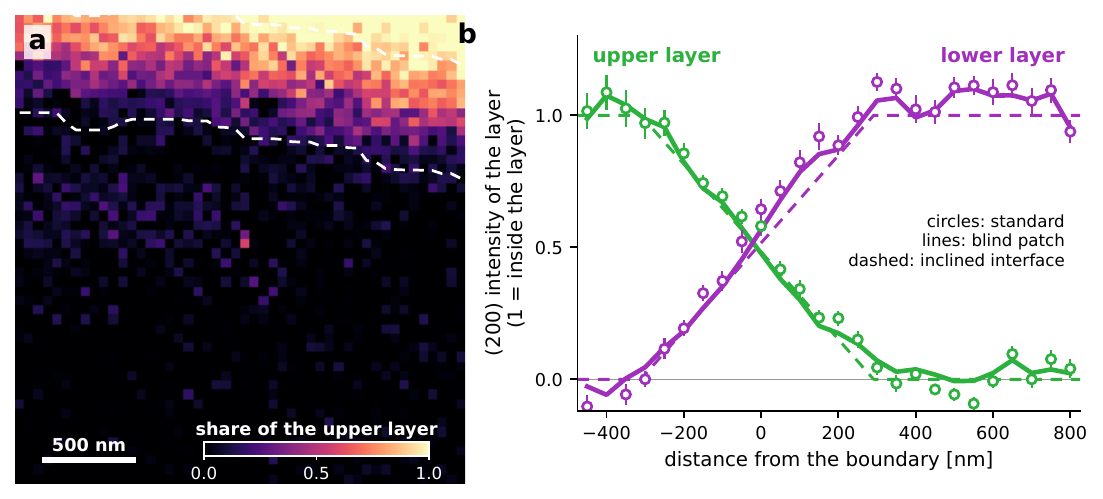}
\caption{\textbf{The intensities of the two layers across the boundary.} a) Share of the upper layer in the (200)
intensity at every position of scan~1, from blind-patch patterns. For each layer the intensity is taken in a window of
$\pm$\ang{12} on its arcs, minus the mean of the two windows midway between the layers. The dashed lines mark the band
of (b). Scale bar 500\,nm. b) Intensity of each layer against the distance from the boundary, divided by its mean far
inside the layer (mean over the positions at the same distance; bars, standard error). Circles, standard patterns;
solid lines, blind-patch patterns; dashed lines, a straight ramp fitted to the standard patterns, as expected when the
layers meet at a flat interface that is inclined to the section and each layer diffracts in proportion to the
thickness it fills. The ramp is 600\,nm wide in scan~1 and 660\,nm in scan~2; for a section 200\,nm thick this is an
interface at about \ang{18} to the plane of the section. The standard patterns, which the network has not touched,
show the same ramp.}
\label{fig:S_share}
\end{figure}

\begin{figure}[h]
\centering\fig[.95\textwidth]{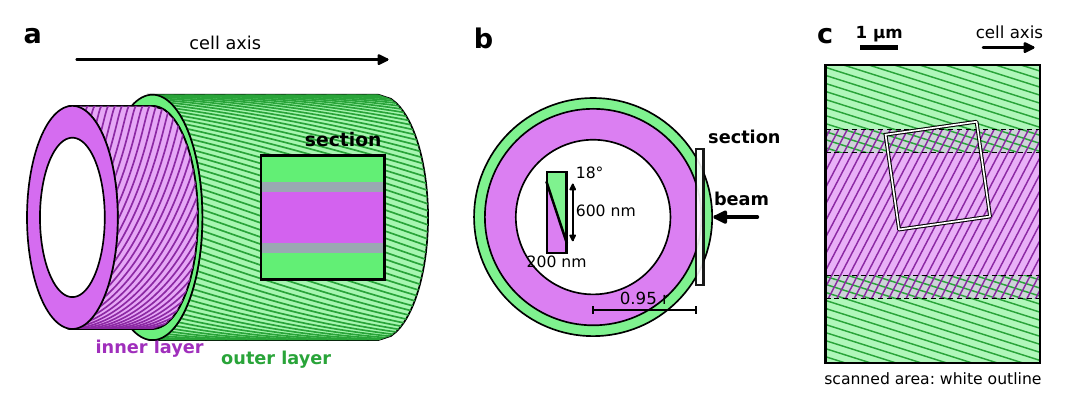}
\caption{\textbf{A section cut along the side of a layered cell wall would give the measured map (schematic).}
a) A cell wall drawn as two layers of helically wound microfibrils, and a section cut from its side, parallel to the
cell axis. b) The cut seen along the cell axis. A plane at the distance $h$ from the axis meets a layer of radius $r$ at
the angle $\arccos(h/r)$, so the measured \ang{18} place the section at $h = 0.95\,r$ of the interface between the
layers. Inset: the interface inside the section, to scale. c) The section as the beam sees it: one layer, a band in
which both layers are in the beam, and the other layer; the microfibrils of the two layers appear as two sets of
straight lines. The white outline is the scanned area of Figure~4a. In the map the microfibrils lie at \ang{18} and
\ang{62} to the boundary, on opposite sides of it; if the boundary runs along the cell axis, these are the microfibril
angles of the two layers. Not measured, and assumed for the drawing: the radius of the cell (7\,$\mu$m), which of the
two layers is the outer one, and the sense of the helices. The rotation between scan and detector axes is known to
about \ang{10} only, which limits the two angles in the same way.}
\label{fig:S_geometry}
\end{figure}

\begin{figure}[h]
\centering\fig[.95\textwidth]{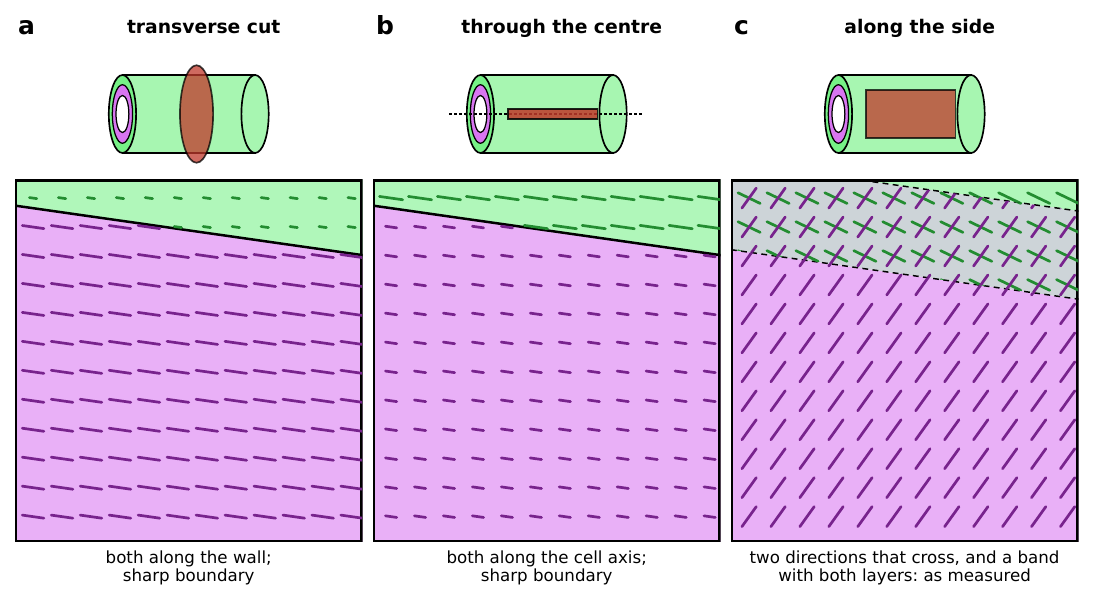}
\caption{\textbf{Three ways of cutting a layered cell wall, and what each predicts for the map.} A microfibril wound
at a helix angle around the cell is seen by the beam only through its part at right angles to the beam. Each panel
shows the cut (red) and the predicted map of the scanned area for two layers of different helix angle and opposite
sense; the length of a stick is the share of the microfibril that lies in the plane of the section. a) Transverse
cut, beam along the cell axis: the microfibrils of both layers appear along the wall, parallel to the boundary.
b) Longitudinal cut through the center of the cell: both appear along the cell axis, again parallel to the boundary.
In (a) and (b) the interface between the layers is parallel to the beam, so the boundary is sharp. c) Longitudinal
cut along the side of the cell, beam along the wall normal: the two layers appear at their own angles to the boundary
and cross, and the interface is inclined to the section, which gives a band with both layers in the beam. Panel (c)
is drawn with the measured angles and band width and matches the data: two directions at \ang{18} and \ang{62} to the
boundary and a band 600\,nm wide (Figure~4a and Figure~S15).}
\label{fig:S_cuts}
\end{figure}

\end{document}